\documentclass[11pt,a4paper]{article}
\pdfoutput=1

\usepackage[left=0.8in,right=0.8in,top=1.0in,bottom=1.2in]{geometry}

\usepackage{mathrsfs,graphicx,rotating,amsmath,amsfonts,mathtools,booktabs,amssymb,wasysym,caption}
\usepackage{cite}
\usepackage{hyperref}
\usepackage{authblk}
\usepackage{slashed}
\usepackage[table,xcdraw,dvipsnames]{xcolor}
\usepackage{graphicx}
\usepackage{bbold}
\usepackage[utf8x]{inputenc}
\usepackage[english]{babel}
\usepackage{multirow,multicol}
\usepackage{epstopdf}
\usepackage{bbm}
\usepackage{changepage}
\usepackage{appendix}
\usepackage{libertine}
\usepackage{braket}
\usepackage{wasysym}
\usepackage{empheq}
\usepackage{cancel}
\usepackage{enumitem}
\usepackage{mathrsfs}
\usepackage{lmodern}
\usepackage{tabularx}
\usepackage{multicol}
\usepackage{multirow}
\usepackage{color}
\usepackage{mathtools}
\usepackage{verbatim}
\usepackage{arydshln}
\usepackage{url}
\usepackage[normalem]{ulem}
\usepackage{youngtab}

\newcommand{\gsim}{\lower.7ex\hbox{$\;\stackrel{\textstyle>}{\sim}\;$}}
\newcommand{\lsim}{\lower.7ex\hbox{$\;\stackrel{\textstyle<}{\sim}\;$}}

\title{\textbf{Supersymmetry from 1980 to 2000}}
 
\author{Riccardo Barbieri}
\affil{Scuola Normale Superiore, Piazza dei Cavalieri 7, 56126 Pisa, Italy}

\begin{document} 
\maketitle

\abstract{ A synthetic description of the development of supersymmetry in the context of particle physics from 1980 to the year 2000 with a suspended conclusion, as part of the 4th International Symposium on the History of Particle Physics, CERN, November 2025
}

\tableofcontents 

\newpage

\section{The 70's (a necessary anticipation): A unique extension of symmetries in Field Theory}
\label{70}

The success of the Standard Model,  clearly  emerged in the seventies, made Field Theory  and its symmetries, local or global, continuous or discrete, the main tools to be used in the description of Particle Physics. Not surprisingly therefore the unique character of supersymmetry (SUSY) as a symmetry capable to establish relations in relativistic theories among particles of different spins attracted  interest  already in the seventies, giving rapidly rise to the explicit construction of different supersymmetric field theoris up to supergravity. With their remarkable properties, - non-renormalization theorems, in some cases full finiteness, in some others even exact solvability -,  it is fair to say that SUSY has led in the following decades to much of the most interesting work in quantum field theories or in connection with string theory, although not described here for brevity. 

This origin of SUSY makes it totally justified to say that, if proven directly relevant in the real world - and here we mean with the discovery of at least a pair of particles of different spin related to each other by a supersymmetric transformation - this would represent a striking success of pure theory insight. At the same time, while indirectly inspired, as said, by the very success of the Standard Model, this would  clearly be at odds with the case of the history of the Standard Model itself with its fully bottom-up construction, made of a continuous intertwining of experimental discoveries, phenomenological ideas and the search for mathematical consistency.

\section{The 80's : The {\it hierarchy problem} and the quest for {\it naturalness}}
\label{80}

What made SUSY by far the most intensive effort in Beyond the Standard Model (BSM) since the beginning of the 80's and certainly up to the year 2000 has been the focus on the {\it hierarchy problem}, already clearly emerged in the 70's in different contexts. The view that one had  of the problem can be expressed by a question: 
{\it Can physics at the ElectroWeak  scale be described without knowing what happens at any shorter scale, whatever it can possibly be up to the Planck scale, as it is the case in atomic or in nuclear physics?}  With reference to the SM the negative answer  was coming from the following intertwined reasons:
\begin{itemize}

\item The Higgs mass is  quadratically sensitive to the UV cutoff due to quantum fluctuations, $\delta m_H^2=k\Lambda^2, k\approx 10^{-2}$;
\item In fact the Higgs mass receives contributions from any scale $M_i$,  to which the Higgs couples, of the form $\delta m_H^2=k_iM_i^2$;
\item No symmetry enhancement occurs as $m_H\rightarrow 0$, unlike the case in which one makes to vanish a fermion or a vector boson mass.

\end{itemize}

One could in fact formulate a more drastic related question, in a sense at the heart of reductionism: {\it Can one do physics at all without separation of scales?}
The largely prevailing answer was again no, according to the very philosophy of Effective Field Theory  as it emerged in the 70's and could be briefly summarised as follows: The physics of particles  with energies much less than a scale $M$ can be described to a sufficient precision by a truncated version of the relevant theory  only involving particles with mass $m\ll M$ and without knowing the details of what happens at shorter scales than $1/M$. Note that one comes across the hierarchy problem whenever one considers any conceivable extension of the Standard Model rather than focussing on the Standard Model in itself.

The hope that SUSY could solve this problem clearly emerged in the 80's with, in fact, a 1979 anticipation by Maiani, as quoted in \cite{Maiani:1979cx}: {\it In a SUSY theory one could hope to obtain that the bare curvature of $V(H)$ vanishes and it is not renormalized}. Some SUSY extensions of the Standard Model were in fact already being developed in the 70's, but without any connection to the hierarchy problem. Could that be due to the fact that the Higgs model had yet to be fully accepted? In any event the connection of SUSY with the  hierarchy problem gave rise to an explosion of new ideas and results, briefly recalled here:
\begin{itemize}

\item 1981: The first SUSY Grand Unified Theory  is constructed \cite{Dimopoulos:1981zb} with an explicit soft SUSY breaking, calling in particular attention to the effect on unification of the gauge couplings (see below);
\item 1982: The spontaneous SUSY breaking is discussed with its transmission to the SUSY partners of the Standard Model  particles  by gravity \cite{Barbieri:1982eh,Chamseddine:1982jx} or gauge mediation \cite{Dine:1981gu,Alvarez-Gaume:1981abe}, giving rise to the birth of the Minimal Supersymmetric Standard Model (MSSM) and its variations;
\item 1982: The mass squared of the Higgs boson, generated at high energy by SUSY breaking, can be driven negative by radiative corrections proportional to the Yukawa couplings of the heaviest fermion(s), thus relating ElectroWeak symmetry breaking to SUSY breaking\cite{Ibanez:1982fr};
\item 1983: A discrete symmetry, $R_p$, desired to avoid the breaking of Baryon and Lepton numbers at too low energies, is pointed out to make the Lightest SUSY Particle (LSP) stable and, as such, a natural Dark Matter (DM) candidate \cite{Goldberg:1983nd,Ellis:1983ew};
\item 1986/87: In the MSSM or in its variants SUSY indeed screens the Higgs mass from any scale above the mass $m_{\tilde{p}}$ of the {\it s-particles} and makes $m_H$ {\it natural}. Barring any fine-tuning in the MSSM parameter space (precisely which one?), - a tuning which allows to separate $m_{\tilde{p}}$ from $m_H$ -, this led to the ({\it a posteriori} wrong) expectation that some  {\it s-particles} had to be discovered at LEP \cite{Barbieri:1987fn};
\item 1988: The coherent  cross section of a neutralino with a nucleus via Higgs exchange is quantified as the dominant effect in determining the spin-independent signal rate in LSP=DM searches \cite{Barbieri:1988zs}.
\end{itemize}

\begin{figure}[h]
\centering
\includegraphics[clip,width=.55\textwidth]{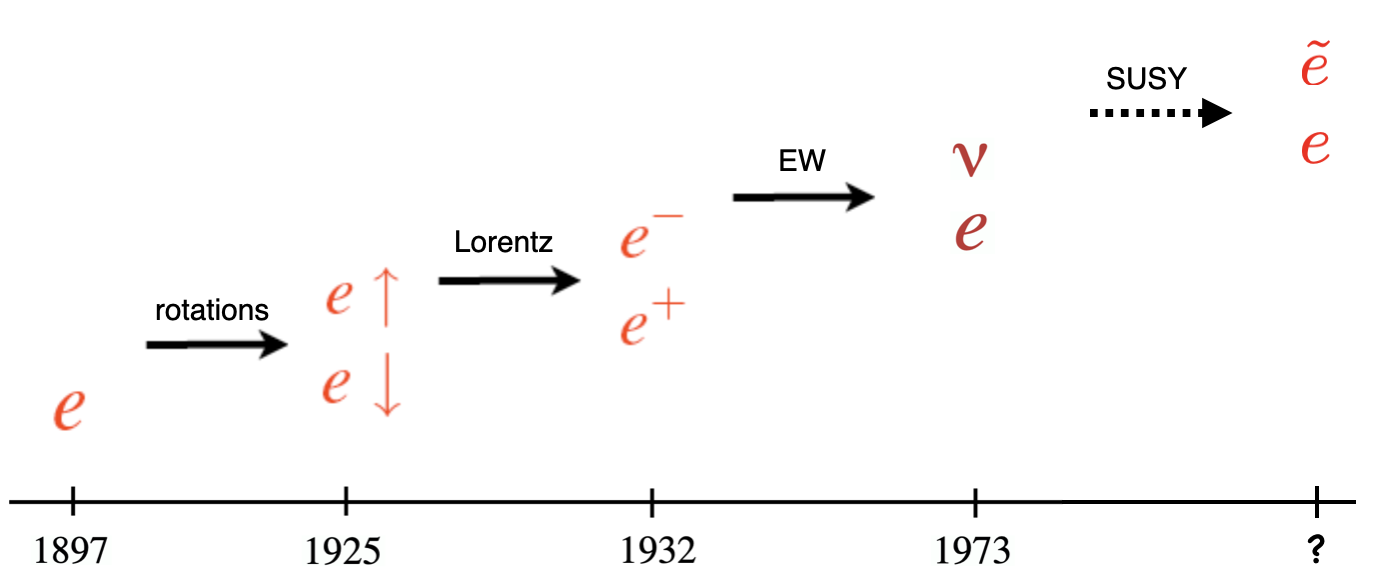}
\caption{\small  
A brief history of the electron, up to the hoped discovery of its s-partner, $\tilde{e}$, showing the role of symmetries in introducing new degrees of freedom. 
Note in particular that, in absence of ElectroWeak symmetry breaking, the neutrino and the left-handed electron are undistinguishable particles.}
\label{electron}
\end{figure}

In summary at the end of the 80's, just before the starting of LEP operation, and of SLC at Stanford, the hope for SUSY discovery was strong. Some skeptics remained, being especially unhappy by the increase of the number of particles relative to the SM. In the attempt to convince them I often used Fig.  \ref{electron}. 

\section{The 90's: The searches for SUSY up to the {\it LEP paradox}}
\label{90}

\begin{figure}[h]
\centering
\includegraphics[clip,width=.35\textwidth]{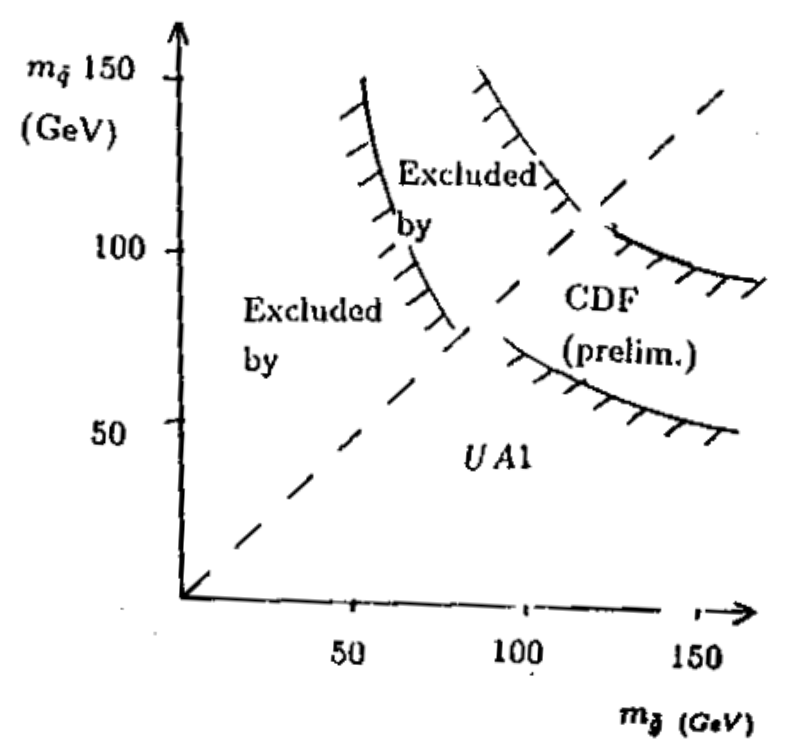}
\caption{\small  
A representative  negative result for SUSY searches at $p\bar{p}$ colliders, under  suitable  hypotheses  (1989)}
\label{pbarp}
\end{figure}

Although the 80's had already seen the search for SUSY especially at $p\bar{p}$ colliders, with a representative result summarised in Fig \ref{pbarp} under  suitable strong hypotheses, the attention for SUSY searches concentrated on LEP for the entire decade of the 90's, as described in the following talk at this Conference.
A few facts are worth recalling in this decade. 

\begin{figure}[h]
\centering
\includegraphics[clip,width=.35\textwidth]{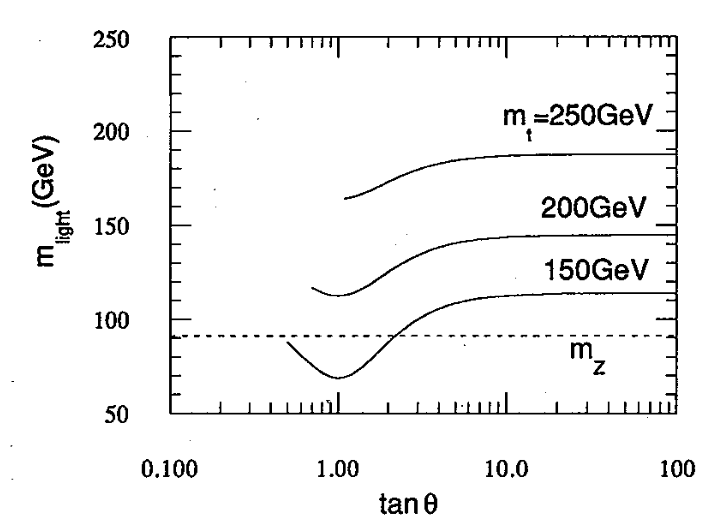}
\caption{\small  
Upper bound on the lightest SUSY Higgs boson mass in the MSSM,  taken from \cite{Okada:1990vk}.}
\label{Higgs_mass}
\end{figure}

Already in 1990, less than one year after the beginning of LEP operation, at a meeting in Cogne, - as usual in those times with the participation of the CERN DG and  of the spokespersons of the experiments -, discussing the issue of the energy extension of LEP in its second phase, LEP2, the question of the lightest SUSY Higgs mass came about. It was known in fact that in the MSSM at tree level at least one Higgs had to be lighter than the Z boson and potentially visible in $e^+e^-\rightarrow Z+H$.
In the same year four theory groups made  independent calculations of the one loop corrections to this mass with a typical conclusion shown, e.g., in Fig. \ref{Higgs_mass} with some simplifications. The strong dependence on the top mass of this bound was resolved in 1995 with the top discovery by CDF and D0 at a value of the top mass, 175 GeV, well consistent with the range anticipated by the  ElectroWeak precision measurements at LEP.

\begin{figure}[h]
\centering
\includegraphics[clip,width=.55\textwidth]{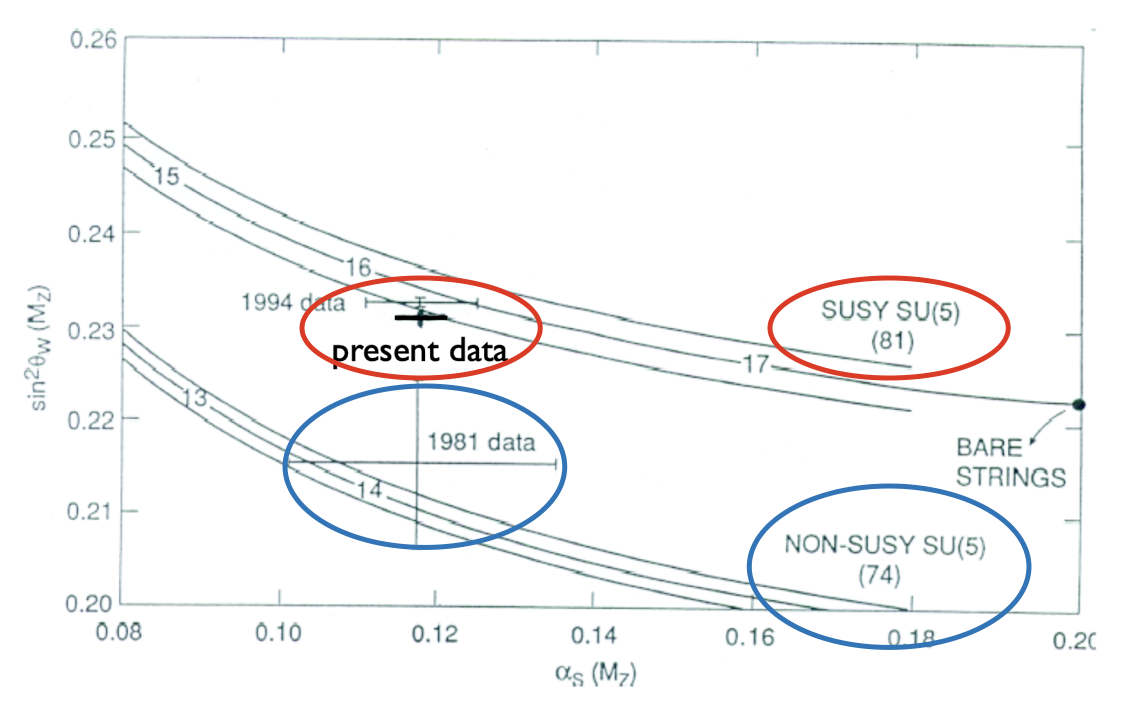}
\caption{\small  
Gauge coupling unification in SUSY and in standard $SU(5)$ Grand Unified Theory. The numbers on the triple lines indicate the unification scale in GeV on a logarithmic decimal basis (dated around 2000, with high threshold corrections neglected)}
\label{GUT}
\end{figure}

Again in a short time after the beginning of LEP operation - in 1991 - an encouragement to SUSY advocates came from the observation that gauge coupling unification worked better in SUSY than in standard Grand Unified Theory as made clear in Fig. \ref{GUT} (probably dated at the end of the 90's, with superheavy  threshold corrections neglected).

The end of the decade, however, gave rise to the perception  of a {\it LEP paradox}, as it was called, perhaps also due to the too strong expectations in the previous decade.

On one side the LEP precision measurements boosted the evidence for a perturbative Higgs physics, as expected in SUSY, against the case of a strongly interacting Higgs. This was based both on the indirect bound on the Higgs mass itself, below about 200 GeV, and on the Multi TeV lower bounds on the scale of suitable Effective Field Theory operators that could have signalled the proximity to the Fermi scale of a new strong interaction. 

On the opposite side, two obvious questions became pressing: {\it Where are the SUSY particles? Where is the lightest SUSY Higgs?} About the first question, with a fine-tuning up to $10\%$, charginos and neutralinos lighter than the $Z$ were expected in models with a SUSY mediation scale at unification. A  so called {\it little hierarchy problem} was emerging. At the same time the second question  gave rise to a heated discussion, already raised, as mentioned above, at the beginning of the decade, about the maximal extension of the LEP2 energy for the Higgs search, with relevance to the competition with Fermilab on the same search and to the timing of the LHC commissioning. 

\section{A suspended conclusion}
\label{conclusion}

The end of the 2000s sees a kind of suspended conclusion for SUSY. 

As mentioned, i) ElectroWeak symmetry breaking, ii) the Lightest SUSY Particle as Dark Matter and iii) gauge coupling unification could be considered as indirect evidences for SUSY, beyond {\it naturalness}. Unfortunately, at least at that time, none of them were seen as capable of producing a {\it strong} bound on some of the s-particle masses and couplings, i.e. a bound  both sufficiently model independent and clearly attainable in direct searches at a future collider as LHC.  

Meanwhile  two pending questions remained unanswered:

 {\it What about the cosmological constant?} From an Effective Field Theory point of view the hierarchy and the cosmological constant problems fully share a common nature, with SUSY capable to take care of the first but not - to the best that we can tell -  of the second one, needless to say after supersymmetry breaking. In 1998 the Nobel prize was assigned  for the discovery of the accelerated expansion of the universe that can be interpreted as the effect of a cosmological constant with an order of magnitude value anticipated by Weinberg on the basis of anthropic arguments, at least as an upper bound. A possible understanding of the hierarchy problem as well was put forward in the same context at about the same time.

 {\it No fundamental scalar particle in nature?} It is a striking fact that every scalar particle observed in nature, except perhaps for the Higgs boson, is a composite rather than an elementary state. This is  true as well for the  quantum state, made of Cooper pairs, responsible for superconductivity via a physical process that may be seen, to some extent, as a conceptual progenitor of ElectroWeak symmetry breaking by the Higgs condensate. If the answer to the above question were yes, the role of SUSY  as relevant in the real world would be weakened. Also, but certainly not only, for this reason - evading for once the recommendation by the organisers of this Conference to stay strictly  within the 1980-2000 time period - I claim that to test the nature of the Higgs boson is a main open task of Particle Physics still today. In particular this calls for  bridging the two-order-of-magnitude gap in the precision to which  the gauge and the Higgs sectors of the SM are currently tested, a task not within reach of the High Luminosity LHC.

\bibliographystyle{JHEP}
\bibliography{references-SUSY}
\end{document}